\documentclass[11pt]{article}
\usepackage[journal=jcap,stage=submission,logging=stdout]{jsty3-author}
\let\linenumbers\relax
\usepackage{booktabs}
\ExplSyntaxOn
\clist_if_exist:NF\l_shrinkables_cl{\clist_new:N\l_shrinkables_cl}
\clist_map_inline:nn{arxiv,keywords,proceedings,related,subheader}{\skip_if_exist:cF{l_#1_after_skip}{\skip_new:c{l_#1_after_skip}}}
\ExplSyntaxOff
\frontOptions{compact}
\ExplSyntaxOn
\skip_set:Nn \l_header_after_skip {-15pt}
\ExplSyntaxOff

\title{An Applicability Criterion for Relativistic Fluids: From Multipole Dynamics to Neutrino Decoupling}

\author{a,b,c}{Xiao-Lin Li}{lixiaolin25@mails.ucas.ac.cn}{}
\author{d}{Man-Jia Liang}{liangmanjia21@mails.ucas.ac.cn}{}
\author{e,f,d}{Jun-Rong Lai}{clare5251ljr@gmail.com}{}
\author{g,a,h}{Zi-Ren Luo}{luoziren@imech.ac.cn}{}
\author{e,g,*}{Jia-Xiang Liang}{liangjiaxiang25@mails.ucas.ac.cn}{}
\author{g,a,h,*}{Peng Xu}{xupeng@imech.ac.cn}{}

\affiliation{a}{School of Fundamental Physics and Mathematical Sciences, Hangzhou Institute for Advanced Study, University of Chinese Academy of Sciences, Hangzhou 310024, China}
\affiliation{b}{National Time Service Center, Chinese Academy of Sciences, Xi'an 710600, China}
\affiliation{c}{University of Chinese Academy of Sciences, Beijing 100049, China}
\affiliation{d}{Institute of Mechanics, Chinese Academy of Sciences, Beijing 100049, China}
\affiliation{e}{International Centre for Theoretical Physics Asia-Pacific, University of Chinese Academy of Sciences, Beijing 100190, China}
\affiliation{f}{School of Physical Sciences, University of Chinese Academy of Sciences, Beijing 100049, China}
\affiliation{g}{Center for Gravitational Wave Experiment, National Microgravity Laboratory, Institute of Mechanics, Chinese Academy of Sciences, Beijing 100190, China}
\affiliation{h}{Taiji Laboratory for Gravitational Wave Universe (Beijing/Hangzhou), University of Chinese Academy of Sciences, Beijing 100049, China}

\note{*}{Corresponding authors.}

\abstract{The conventional Knudsen number neither distinguishes between
relativistic fluid closures nor quantifies their errors, whereas solving the
full Boltzmann hierarchy is often unnecessarily expensive. Starting from the
linearized Boltzmann equation for massless particles on a flat FLRW
background, we construct a quantitative applicability criterion by
interleaving angular moments with their time derivatives, each weighted by an
effective timescale that combines collisions, free streaming, and cosmic
expansion. Truncating this sequence after successive entries separates
angular truncation from shear relaxation lag and recovers, in alternation,
hyperbolic closures (perfect fluid, Israel--Stewart) and diffusion-corrected
closures (Navier--Stokes, a regularized 13-moment analogue). We test the
criterion against kinetic solutions for neutrino decoupling with a 39-channel
weak-reaction network. Each closure's $1\%$ error boundary tracks the
excitation of its first omitted component (quadrupole, scaled quadrupole
derivative, or octupole). The criterion also captures a long-wavelength
reversal: the Navier--Stokes stress overshoots the kinetic quadrupole, so
Navier--Stokes loses $1\%$ accuracy before the perfect fluid ($0.97$ vs.\
$0.78\,\mathrm{MeV}$ at the longest wavelength studied, measured on the first
three electron-flavour moments).
\par\smallskip\noindent{\footnotesize\textbf{Keywords}\enspace cosmological neutrinos, cosmological perturbation theory, astrophysical fluid dynamics\par}}

\begin{document}

\section{Introduction}
\label{sec:introduction}

Relativistic hydrodynamics is widely used to model cosmological plasmas in the
early Universe and other relativistic many-particle systems. Yet a fluid
description is not a single approximation: a perfect fluid neglects shear
stress altogether, the conventional Navier--Stokes (NS) law relates it
algebraically to the instantaneous velocity gradient, an Israel--Stewart (IS)
theory allows it to relax towards the NS value over a finite time, and
higher-order regularized theories retain additional non-equilibrium
moments~\cite{Eckart1940,IsraelStewart1979,HiscockLindblom1983,StruchtrupTorrilhon2003}.
In practice, the choice among these closures has largely relied on physical
intuition about the system and the observables of interest. When a quick
validity check is needed, the conventional Knudsen number
$\mathrm{Kn}=\lambda_{\mathrm{mfp}}/L$, comparing the microscopic mean free
path with a macroscopic length scale $L$~\cite{Grad1949}, offers an
inexpensive and intuitive rule of thumb. However, a single scale ratio cannot
tell which level of closure is required, where one closure fails relative to
another, or how large the resulting error is.

A more discriminating diagnostic must be grounded in kinetic dynamics.
Relativistic moment theories separate slowly relaxing modes that must be
evolved dynamically from faster modes that can be approximated
algebraically~\cite{Denicol2012}. In expanding plasmas, successive truncations
of the moment hierarchy yield ideal, viscous, and transient descriptions and
clarify how higher moments feed back onto the
stress~\cite{BlaizotYan2020,BlaizotYan2021,Berges2021}, while the accuracy of
a transient constitutive law also depends on how rapidly its driving force
varies in time~\cite{WagnerGavassino2024}.

Related truncation ideas appear across transport theory. In radiative
transfer, retaining one additional angular moment while neglecting its time
derivative produces a diffusion correction~\cite{SeiboldFrank2009}, and other
closures minimize the transport-equation residual~\cite{ZhengMcClarren2016}.
In cosmology, the finite relaxation time of shear stress modifies acoustic
damping~\cite{MaartensTriginer1998}, and the tight-coupling expansion for
photons incorporates both octupole feedback and the time derivative of the
shear stress~\cite{Doran2005,Blas2011}. For interacting neutrinos, the angular
hierarchy and its momentum dependence likewise govern the accuracy of
tight-coupling approximations%
~\cite{MaBertschinger1995,CyrRacine2014,Oldengott2015,Oldengott2017}.

Building on these ideas, we organize the linearized Boltzmann multipole
hierarchy into an interleaved sequence of angular moments and
timescale-weighted time derivatives so that each fluid closure corresponds to
a definite prefix truncation and a specific first omitted component. To test
whether these omitted components govern actual closure errors under realistic
microphysics, we examine linear scalar perturbations during early-Universe
neutrino decoupling on a flat expanding background, where declining
weak-interaction rates drive the system continuously from tight coupling to
free streaming across a shared 39-channel reaction
network~\cite{Dolgov2002,HannestadMadsen1995,Mangano2005,Grohs2016}.

The paper is organized as follows. In section~\ref{sec:boltzmann}, we
construct the interleaved moment--derivative sequence and show how its prefix
truncations distinguish angular truncation from shear relaxation lag. In
section~\ref{sec:neutrino}, we benchmark the perfect-fluid, NS, and IS-type
closures against full kinetic solutions during neutrino decoupling, decompose
the projected errors into omitted and retained contributions, and compare the
$1\%$ error boundaries with the corresponding excitation fronts and
common-observable controls. Section~\ref{sec:conclusion} summarizes our
findings and discusses their implications for hybrid cosmological Boltzmann
solvers~\cite{Lewis2000,Blas2011} and extensions beyond linear massless
perturbations.

\section{The Boltzmann hierarchy and fluid closures}
\label{sec:boltzmann}

\subsection{Angular moments and their time derivatives}
\label{subsec:hierarchy}

\begin{figure}[t]
  \centering
  \includegraphics[width=\textwidth]{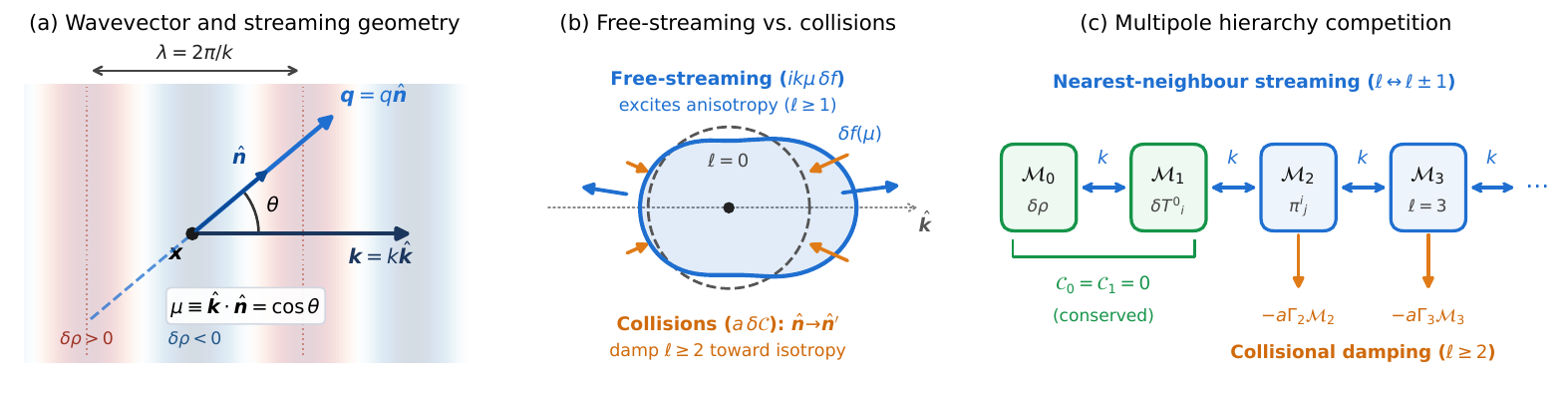}
  \caption{Free streaming and collisional relaxation of a scalar Fourier mode.
  (a)~The comoving wavelength is $\lambda=2\pi/k$. A particle at $\boldsymbol{x}$
  propagates along $\hat{\boldsymbol{n}}$ at an angle $\theta$ to the wavevector
  $\boldsymbol{k}$. (b)~Streaming generates angular structure from a monopole
  perturbation. Scattering redistributes the directions of propagation.
  (c)~Streaming couples neighbouring multipoles in
  eq.~\eqref{eq:spectral_angular_hierarchy}. The damping rates $a\Gamma_\ell$
  and vanishing collision terms at $\ell=0,1$ refer to the conserving relaxation
  model of eq.~\eqref{eq:collision_model}.}
  \label{fig:boltzmann_geometry}
\end{figure}

We consider massless particles in a spatially flat
Friedmann--Lema\^{\i}tre--Robertson--Walker (FLRW) spacetime with line element
$ds^2=a^2(\eta)(-d\eta^2+d\boldsymbol{x}^2)$. Here $\eta$ is conformal time,
$\boldsymbol{x}$ denotes comoving coordinates and $a$ is the scale factor.
An isotropic gas of massless particles satisfies $P=\rho/3$ at any collision
rate. Even in the absence of collisions, cosmological redshifting preserves
the shape of an initially thermal spectrum in an isolated gas. Spatial
perturbations distinguish the two regimes because free streaming generates
angular anisotropy and collisions tend to suppress it.

Let $p^i$ be the spatial coordinate components of the four-momentum.
The energy measured by a comoving observer with four-velocity $u^\mu$ is
$E=-p_\mu u^\mu=ap^0=(g_{ij}p^ip^j)^{1/2}$.
The distribution $f(x^\mu,p^i)$ obeys the relativistic Boltzmann equation
\begin{equation}
  p^\mu\frac{\partial f}{\partial x^\mu}
  -\Gamma^i_{\alpha\beta}p^\alpha p^\beta
  \frac{\partial f}{\partial p^i}
  =\mathcal I[f],
  \label{eq:relativistic_boltzmann}
\end{equation}
where $\Gamma^i_{\alpha\beta}$ are the Christoffel symbols and $\mathcal I[f]$
is the invariant collision integral. We write the comoving momentum as
$\boldsymbol{q}=q\hat{\boldsymbol{n}}$, where $q=aE$ and $\hat{\boldsymbol{n}}$
is the direction of propagation in the local orthonormal frame. Without
metric perturbations, $q$ is constant along a collisionless trajectory.
We write $f=\bar f(\eta,q)+\delta f$ and subtract the homogeneous equation.
For a linear scalar mode with comoving wavevector
$\boldsymbol{k}=k\hat{\boldsymbol{k}}$, the perturbation obeys
\begin{equation}
  \delta f'+ik\mu\,\delta f=a\,\delta\mathcal C,
  \qquad \mu\equiv\hat{\boldsymbol k}\cdot\hat{\boldsymbol n},\qquad
  f'\equiv\frac{\partial f}{\partial\eta},
  \label{eq:linear_boltzmann}
\end{equation}
where the derivative is taken at fixed $q$ and
$\delta\mathcal C$ is the linear perturbation of $\mathcal C[f]=\mathcal I[f]/E$.
The factor $a$ follows from $p^0=E/a$.

We expand the angular dependence of $\delta f$ in Legendre polynomials
(figure~\ref{fig:boltzmann_geometry})~\cite{MaBertschinger1995},
\begin{equation}
  \delta f(\eta,k,q,\mu)
  =\sum_{\ell=0}^{\infty}(-i)^\ell(2\ell+1)
  F_\ell(\eta,k,q)P_\ell(\mu),
  \label{eq:angular_expansion}
\end{equation}
where $F_\ell$ is the multipole of order $\ell$. For a species with internal
degeneracy $g$, we define the comoving energy moments
\begin{equation}
  \mathcal M_{\ell}(\eta,k)
  \equiv\frac{g}{2\pi^2}
  \int_0^\infty dq\,q^{3}F_\ell(\eta,k,q),
  \label{eq:angular_moments}
\end{equation}
where the first three moments determine the scalar perturbations of the
energy--momentum tensor (table~\ref{tab:low_order_moments}).

\begin{table}[t]
  \centering
  \small
  \setlength{\tabcolsep}{6pt}
  \renewcommand{\arraystretch}{1.25}
  \begin{tabular}{@{}cll@{}}
    \toprule
    Order $\ell$ & Macroscopic meaning & Fluid perturbation \\
    \midrule
    $0$ & Energy, pressure & $\delta\rho=a^{-4}\mathcal M_{0},\ \delta P=\tfrac{1}{3}\delta\rho$ \\
    $1$ & Energy--momentum flux & $\delta T^0{}_i=-ia^{-4}\hat k_i\mathcal M_{1}$ \\
    $2$ & Anisotropic stress & $\pi^i{}_j=-\big(\hat k^i\hat k_j-\tfrac{1}{3}\delta^i{}_j\big)a^{-4}\mathcal M_{2}$ \\
    \bottomrule
  \end{tabular}
  \caption{Contributions of the first three angular moments to the
    energy--momentum tensor.}
  \label{tab:low_order_moments}
\end{table}

Using $(2\ell+1)\mu P_\ell=(\ell+1)P_{\ell+1}+\ell P_{\ell-1}$ in
eq.~\eqref{eq:linear_boltzmann} and integrating with the weight in
eq.~\eqref{eq:angular_moments} gives
\begin{equation}
  \mathcal M_{\ell}'
  =\frac{k}{2\ell+1}
  \left[\ell \mathcal M_{\ell-1}
  -(\ell+1)\mathcal M_{\ell+1}\right]
  +\mathcal C_{\ell},
  \label{eq:spectral_angular_hierarchy}
\end{equation}
where $C_\ell=(i^\ell/2)\int_{-1}^{1}d\mu\,P_\ell(\mu)\,\delta\mathcal C$ and
$\mathcal C_\ell=(ag/2\pi^2)\int_0^\infty dq\,q^3 C_\ell$.
The first two equations are
\begin{equation}
  \mathcal M_0'+k\mathcal M_1=\mathcal C_0,\qquad
  \mathcal M_1'-\frac{k}{3}\mathcal M_0 +\frac{2k}{3}\mathcal M_2=\mathcal C_1.
  \label{eq:low_order_conservation}
\end{equation}
The quadrupole enters the momentum equation directly. The collision terms
$\mathcal C_0$ and $\mathcal C_1$ describe energy and momentum exchange
between species. In a closed system these terms cancel when summed over
all species, although either can be nonzero for an individual species.

To compare a moment with its rate of change, we multiply the time
derivative by a characteristic time. The first-order kinetic equations
determine the derivatives, so they require no additional initial data.
With $H=a'/a^2$, we combine the conformal streaming and expansion rates
into $\Omega_{\mathrm{macro}}=\sqrt{k^2+(aH)^2}$. For a physical relaxation
rate $\Gamma_\ell\ge0$, we choose the conformal timescale
\begin{equation}
  \tau_{\mathrm{eff},\ell}(\eta,k)
  \equiv \frac{1}{a\Gamma_\ell(\eta)+\Omega_{\mathrm{macro}}(\eta,k)}
  = \frac{1}{a\Gamma_\ell(\eta)+\sqrt{k^2+(aH)^2}},
  \label{eq:tau_eff}
\end{equation}
and define the scaled derivative
\begin{equation}
  \mathcal{D}_\ell(\eta,k)\equiv \tau_{\mathrm{eff},\ell}(\eta,k)\,\mathcal{M}_\ell'(\eta,k).
  \label{eq:scaled_derivative}
\end{equation}

The timescale in eq.~\eqref{eq:tau_eff} interpolates between collisional
and macroscopic timescales. For $\ell=0,1$ we set $\Gamma_0=\Gamma_1=0$
in the derivative weights even when a species exchanges energy and momentum
with the plasma, because collisions conserve the total energy and momentum
and therefore do not damp these moments towards zero as they damp the
moments with $\ell\ge2$. The resulting timescale approaches $k^{-1}$ for $k\gg aH$
and $(aH)^{-1}$ for $k\ll aH$.

For $\ell\ge2$ and $a\Gamma_\ell\gg\Omega_{\mathrm{macro}}$,
$\tau_{\mathrm{eff},\ell}$ approaches the conformal relaxation time
$\tau_\ell=(a\Gamma_\ell)^{-1}$. In this regime $\mathcal D_\ell$ estimates
the change in the moment over one relaxation time at its current rate.
As collisions cease, $\tau_{\mathrm{eff},\ell}$ approaches
$\Omega_{\mathrm{macro}}^{-1}$. For example, free streaming from an
initial monopole gives $\mathcal M_\ell\propto j_\ell[k(\eta-\eta_i)]$,
where $j_\ell$ is a spherical Bessel function. The scaled derivative
$\mathcal D_\ell$ then remains finite and comparable to the oscillation
amplitude of $\mathcal M_\ell$.

We interleave the moments and scaled derivatives in the sequence
\begin{equation}
  \boldsymbol{\mathcal{M}}
  \equiv\big(\mathcal{M}_0,\mathcal{D}_0,\mathcal{M}_1,\mathcal{D}_1,\mathcal{M}_2,\mathcal{D}_2,\mathcal{M}_3,\ldots\big),
  \label{eq:dynamical_sequence}
\end{equation}
with index $m=2\ell+d$, where $d=0$ denotes a moment and $d=1$ its scaled
derivative. The two entries at each order distinguish a closure that
prescribes the moment algebraically from one that evolves it in time.

\subsection{Angular truncation and algebraic closure}
\label{subsec:fluid-closures}

We illustrate the two closure operations with a linear relaxation model
inspired by ref.~\cite{Bhatnagar1954}. We impose energy and momentum
conservation by setting the first two collision terms to zero,
\begin{equation}
  \mathcal C_0=\mathcal C_1=0,\qquad
  \mathcal C_{\ell\geq 2}=-a\Gamma_{\ell}\mathcal M_{\ell}.
  \label{eq:collision_model}
\end{equation}
Solving eq.~\eqref{eq:spectral_angular_hierarchy} by an integrating factor gives
\begin{equation}
\begin{aligned}
  \mathcal M_\ell(\eta)
  &=\mathrm{e}^{-\kappa_\ell(\eta,\eta_0)}
  \mathcal M_\ell(\eta_0)+
  \int_{\eta_0}^{\eta}d\eta'\,
  \mathrm{e}^{-\kappa_\ell(\eta,\eta')}Q_\ell(\eta'),\\
  Q_{\ell}(\eta)&=\frac{k}{2\ell+1}
   \left[\ell \mathcal M_{\ell-1}
   -(\ell+1)\mathcal M_{\ell+1}\right],\\
  \kappa_{\ell}(\eta,s)&=\int_s^\eta d\eta'\,a(\eta')\Gamma_\ell(\eta').
\end{aligned}
\label{eq:formal_solution}
\end{equation}
Collisions attenuate the initial contribution by a factor
$\exp[-\kappa_\ell(\eta,\eta_0)]$. The source $Q_\ell$ couples the
moment to its neighbours, so $\mathcal M_\ell(\eta)$ depends on their
history. An instantaneous constitutive law approximates this integral
response using the current value of the source.

Let $m_{\mathrm{cut}}$ be the index of the last retained entry in
eq.~\eqref{eq:dynamical_sequence}. For $m_{\mathrm{cut}}=2L+1$, we evolve
the moments through order $L$ and set $\mathcal M_{L+1}=0$ in the last
equation. For $m_{\mathrm{cut}}=2L$ with $L\ge2$ and $\Gamma_L>0$, we
also neglect $\mathcal M_L'$ in that equation and solve algebraically
for $\mathcal M_L$. This quasi-stationary approximation gives the diffusion
correction familiar from angular moment methods~\cite{SeiboldFrank2009}.
Although we drop the derivative from the balance equation, the algebraic
value of $\mathcal M_L$ varies as its source and relaxation rate change.

\begin{table}[t]
  \centering
  \small
  \setlength{\tabcolsep}{5pt}
  \begin{tabular}{@{}lcccl@{}}
    \toprule
    Description & $m_{\mathrm{cut}}$ & Last retained & First omitted & Evolution \\
    \midrule
    Perfect fluid & $3$ & $\mathcal D_1$ & $\mathcal M_2$ & Hyperbolic \\
    Navier--Stokes & $4$ & $\mathcal M_2$ & $\mathcal D_2$ & Diffusion correction \\
    IS-type & $5$ & $\mathcal D_2$ & $\mathcal M_3$ & Hyperbolic \\
    R13-type & $6$ & $\mathcal M_3$ & $\mathcal D_3$ & Diffusion correction \\
    Untruncated & $\infty$ & Full sequence & None & Angular hierarchy \\
    \bottomrule
  \end{tabular}
  \caption{Closures of the relaxation model in eq.~\eqref{eq:collision_model}
    ordered by the last retained entry in eq.~\eqref{eq:dynamical_sequence}.
    For even $m_{\mathrm{cut}}$, the last moment is determined algebraically.}
  \label{tab:prefix_closures}
\end{table}

The full hierarchy describes collisionless free streaming when all
collision terms vanish (table~\ref{tab:prefix_closures}). At
$m_{\mathrm{cut}}=6$, the quasi-stationary octupole is
$\mathcal M_3=3k\mathcal M_2/(7a\Gamma_3)$. Substitution adds the damping
term $-9k^2\mathcal M_2/(35a\Gamma_3)$ to the right-hand side of the
equation for $\mathcal M_2'$. The analogy with regularized 13-moment (R13)
theory concerns this diffusive correction to the stress
equation~\cite{StruchtrupTorrilhon2003}.

At $m_{\mathrm{cut}}=5$, the octupole is omitted and the shear stress relaxes
according to the linear IS-type equation~\cite{IsraelStewart1979}
\begin{equation}
  \tau_\pi\frac{d\mathcal M^{\mathrm{IS}}_2}{d\eta}+\mathcal M^{\mathrm{IS}}_2
  =\frac{2k}{5a\Gamma_2}\mathcal M_1,\qquad \tau_\pi\equiv(a\Gamma_2)^{-1}.
  \label{eq:is_closure}
\end{equation}
The quadrupole responds to earlier values of the dipole over a conformal
time of order $\tau_\pi$. We use IS as shorthand for this dynamical
quadrupole closure. In the momentum-resolved calculation of
section~\ref{sec:neutrino}, each closure specifies how we truncate the
angular hierarchy and treat the quadrupole. We retain the momentum and
species indices of the surviving moments.

For $m_{\mathrm{cut}}=4$ we neglect the derivative in eq.~\eqref{eq:is_closure}.
Substituting the resulting NS stress into eq.~\eqref{eq:low_order_conservation}
and using $\mathcal M_0'=-k\mathcal M_1$ gives
\begin{equation}
  \mathcal M_2^{\mathrm{NS}}=\frac{2k}{5a\Gamma_2}\mathcal M_1,\qquad
  \mathcal M_0''+\frac{4k^2}{15a\Gamma_2}\mathcal M_0'+\frac{k^2}{3}\mathcal M_0=0.
  \label{eq:ns_closure}
\end{equation}
At $m_{\mathrm{cut}}=3$, setting $\mathcal M_2=0$ instead gives the
perfect-fluid sound equation
\begin{equation}
  \mathcal M_0''+\frac{k^2}{3}\mathcal M_0=0.
  \label{eq:ideal_fluid_sound_wave}
\end{equation}
For odd $m_{\mathrm{cut}}$, the hyperbolic character of the equations
follows from a change of variables. Restoring the Fourier phase and
rescaling each moment to $(-i)^\ell\sqrt{2\ell+1}\,\mathcal M_\ell$
gives a streaming operator equal to $-ik$ times a real symmetric
tridiagonal matrix with off-diagonal elements
$(\ell+1)/\sqrt{(2\ell+1)(2\ell+3)}$. For even $m_{\mathrm{cut}}$,
eliminating $\mathcal M_L$ adds a term proportional to
$-k^2\mathcal M_{L-1}$ to the last evolution equation. At $L=2$ this
parabolic term gives the conventional NS closure. Causal first-order
relativistic theories in other hydrodynamic frames require a separate
analysis~\cite{Bemfica2022}.

Near local equilibrium, suppose the rates
$\Gamma_{\ell\ge2}\sim\Gamma_{\mathrm{coll}}$ are comparable. Define
$\mathrm{Kn}_k=k/(a\Gamma_{\mathrm{coll}})$ and
$\mathrm{Kn}_H=H/\Gamma_{\mathrm{coll}}$. After the fast transients have
decayed, the balance between streaming from order $\ell-1$ and collisional
damping introduces one factor of $\mathrm{Kn}_k$ per angular order.
If the source and the rates vary on the acoustic and expansion timescales,
a scaled derivative introduces another factor of order
$\mathrm{Kn}_k+\mathrm{Kn}_H$. For $\mathrm{Kn}_k,\mathrm{Kn}_H\ll1$,
we thus obtain
\begin{equation}
\begin{aligned}
  \mathcal{M}_{\ell}&=\mathcal{O}\!\left(\mathrm{Kn}_k^{\ell-1}\right)\mathcal{M}_{1}\qquad (\ell\geq 1),\\
  \mathcal{D}_{\ell}&=\mathcal{O}\!\left[(\mathrm{Kn}_k+\mathrm{Kn}_H)\mathrm{Kn}_k^{\ell-1}\right]\mathcal{M}_1\qquad (\ell\geq 2).
\end{aligned}
  \label{eq:knudsen_scaling}
\end{equation}
In this near-equilibrium limit, the interleaved sequence recovers the
conventional Knudsen hierarchy: successive truncations are ordered by
increasing powers of $\mathrm{Kn}_k$ and $\mathrm{Kn}_H$, explaining why a
single small Knudsen number suffices as a qualitative check. At the same
time, eq.~\eqref{eq:knudsen_scaling} separates spatial free streaming
($\mathrm{Kn}_k$), which governs angular truncation, from cosmic expansion
($\mathrm{Kn}_H$), which enters the scaled derivatives and governs shear
relaxation lag. Consequently, at long wavelengths the quadrupole can remain
small compared with the dipole even when its fractional change over one
relaxation time acquires an $\mathcal{O}(H/\Gamma_2)$ contribution, allowing
the instantaneous NS stress to exceed the kinetic stress as collisions weaken.
To test this mechanism quantitatively as $H/\Gamma_2$ grows towards unity, we
next compare the closures directly against the kinetic solution during
neutrino decoupling.

\section{Testing fluid closures during neutrino decoupling}
\label{sec:neutrino}

As the photon temperature $T_\gamma$ falls through the MeV range,
weak reaction rates decrease rapidly relative to $H$. Neutrinos exchange
energy and momentum less efficiently with the electron--positron--photon
plasma. Electromagnetic interactions keep the plasma in local thermal
equilibrium, so we treat it as a single perfect fluid. We evolve six
neutrino and antineutrino species coupled through 39 two-to-two weak
reaction channels, including scattering on $e^\pm$, pair annihilation,
neutrino scattering, and flavour conversion%
~\cite{HannestadMadsen1995,Mangano2005,Grohs2016,Chluba2026}.

We include Pauli blocking and evolve flavour-diagonal occupation numbers,
omitting coherent flavour oscillations and finite-temperature QED corrections
to the plasma equation of state~\cite{Froustey2020,Pitrou2018,Bennett2021}.
Using the same microphysics, initial conditions, and expansion history for
the first three closures in table~\ref{tab:prefix_closures} (perfect fluid,
NS, and IS) and
the kinetic reference isolates the error due to each closure. 

The background spectra can depart from thermal equilibrium but remain
isotropic. The linearized collision operator therefore couples momenta
and species only within each angular order~\cite{Oldengott2015,Oldengott2017},
\begin{equation}
  \delta C_{\alpha\ell}(q,\eta)=
  \sum_\beta\int_0^\infty\!dq'\,\mathsf J^{(\ell)}_{\alpha\beta}(q,q';\eta)
  F_{\beta\ell}(q',\eta),
  \label{eq:neutrino_collision_jacobian}
\end{equation}
where $\delta C_{\alpha\ell}$ and $F_{\beta\ell}$ are the Legendre
coefficients of the perturbed collision term for species $\alpha$ and
of the distribution perturbation for species $\beta$, respectively.
In appendix~\ref{app:collision_closures} we describe how we discretize
$\mathsf J^{(\ell)}$ and couple the neutrinos to the plasma.

\subsection{Excitation of angular moments and scaled derivatives}
\label{subsec:neutrino-evolution}

\begin{figure}[t]
  \centering
  \makebox[\textwidth][c]{\includegraphics[width=1.10\textwidth]{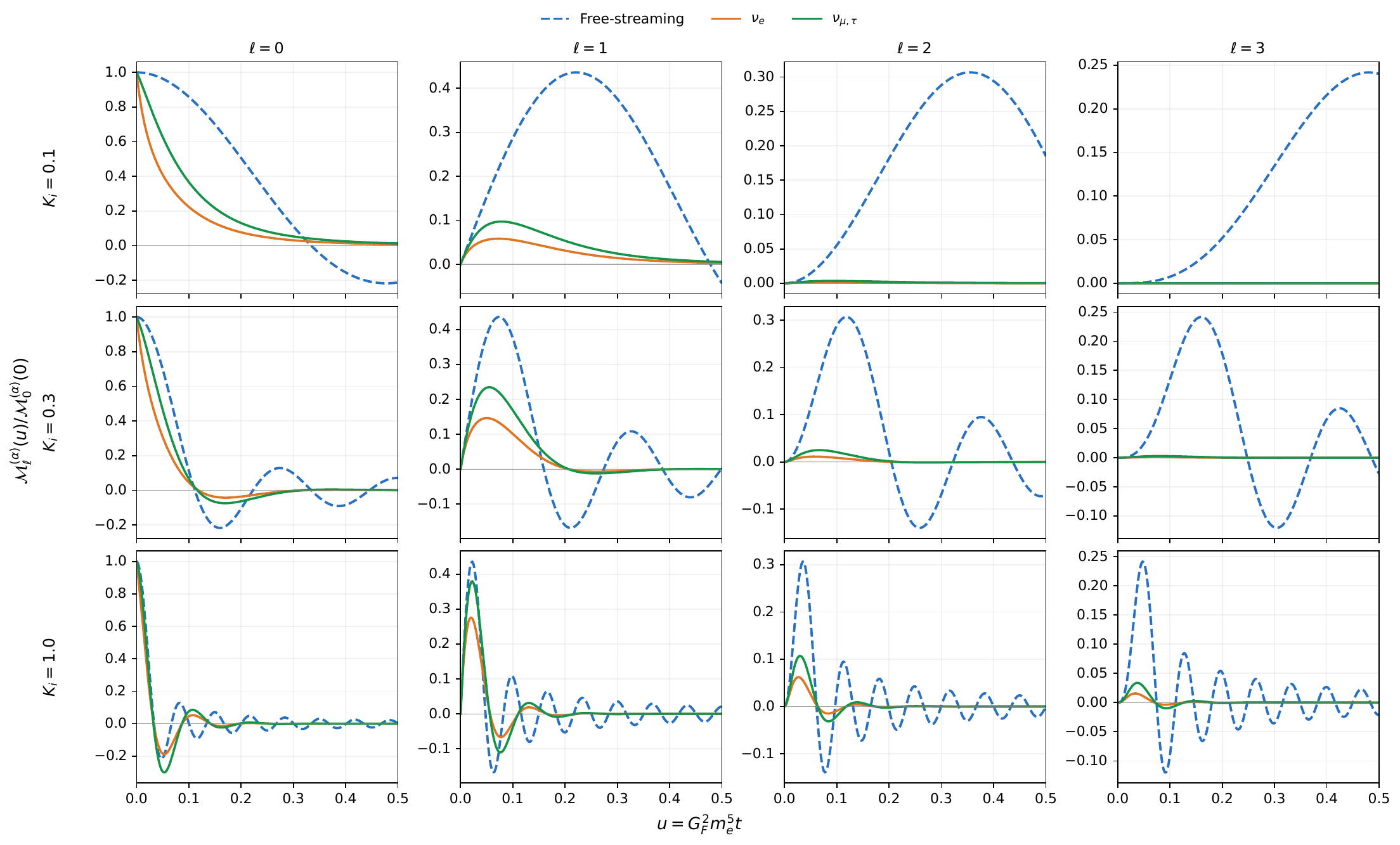}}
  \caption{Evolution of $\mathcal M_\ell^{(\alpha)}(u)/\mathcal M_0^{(\alpha)}(0)$
    in a static bath at $T_\gamma=T_\nu=1\,\mathrm{MeV}$. Rows correspond to
    $K_i=0.1,0.3,1$ and columns to $\ell=0,1,2,3$. The dashed blue curves give
    the collisionless solution $j_\ell[K_i H_i u/(G_F^2m_e^5)]$ for $a_i=1$.
    The solid orange and green curves include weak interactions for $\nu_e$
    and $\nu_{\mu,\tau}$, respectively.}
  \label{fig:multipoles_thermal_benchmark}
\end{figure}

We first verify the weak-interaction collision operator in a static thermal
bath without cosmic expansion, isolating collisional damping from redshifting.
In this calculation we hold the bath at $1\,\mathrm{MeV}$ and
perturb only the neutrinos. We use the comoving Hubble scale $a_iH_i$
of a radiation-dominated universe at the bath temperature solely to
define the dimensionless wavenumber $K_i=k/(a_iH_i)$. We measure proper
time $t$ in terms of $u=G_F^2m_e^5t$, where $G_F$ is the Fermi constant
and $m_e$ the electron mass.

Free streaming transfers the initial monopole perturbation to higher
angular orders (figure~\ref{fig:multipoles_thermal_benchmark}). Weak
scattering suppresses these moments most strongly at $K_i=0.1$. The
unperturbed bath can absorb energy and momentum, so the neutrino monopole
can decay without the acoustic oscillations of the isolated fluid in
eq.~\eqref{eq:ideal_fluid_sound_wave}. The additional charged-current
contribution to $\nu_e e^\pm$ scattering accounts for the difference
between flavours.

\begin{figure}[t]
  \centering
  \includegraphics[width=\textwidth]{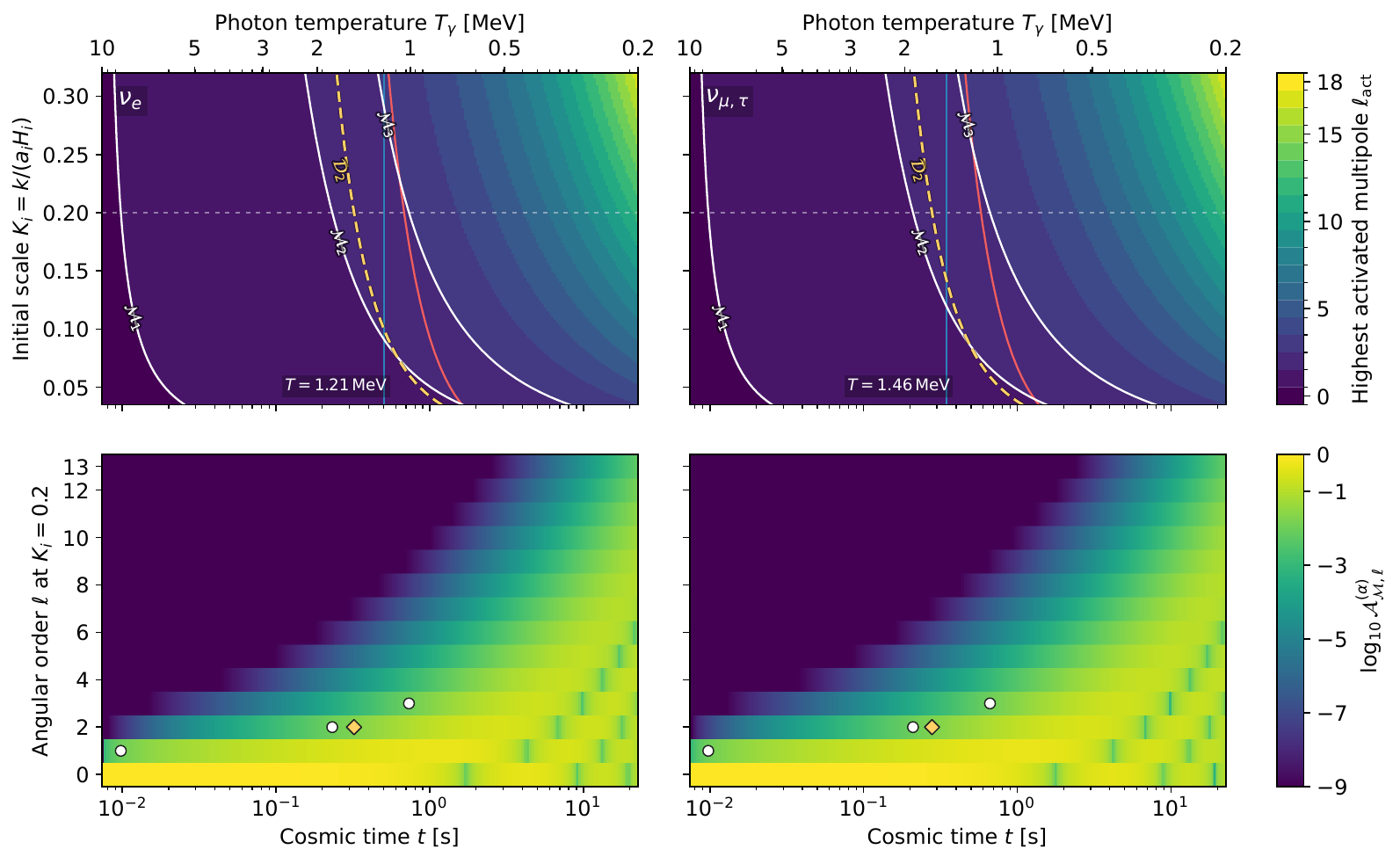}
  \caption{Excitation of angular moments during neutrino decoupling
    ($L_{\max}=24$) for $\nu_e$ (left) and $\nu_{\mu,\tau}$ (right).
    In the upper panels, colour indicates the highest angular order whose
    moment has reached the threshold by the time shown. White curves mark the
    first crossings of $\varepsilon_{\mathrm{act}}=10^{-2}$ by
    $\mathcal M_1,\mathcal M_2,\mathcal M_3$. The dashed gold curve marks
    the crossing by $\mathcal D_2$. Blue lines mark
    $H/\Gamma_{\mathrm{mono}}=1$ at $1.21$ and $1.46\,\mathrm{MeV}$,
    respectively. Red curves mark $k/(a\Gamma_2)=1$. The lower panels show
    $\log_{10}\mathcal A^{(\alpha)}_{\mathcal M,\ell}$ at $K_i=0.2$
    (grey dashed lines above). White circles and gold diamonds mark the
    crossing times of the moments and $\mathcal D_2$, respectively,
    interpolated from the upper panels.}
  \label{fig:neutrino_activation}
\end{figure}

In the expanding Universe, we evaluate $a_iH_i$ in $K_i=k/(a_iH_i)$ at
the initial photon temperature $T_{\gamma,i}=10\,\mathrm{MeV}$. All species
initially share the same fractional temperature perturbation, with only the
monopole excited. We use $N=\ln(a/a_i)$ as the time coordinate and follow
the perturbations down to $T_\gamma\simeq0.2\,\mathrm{MeV}$.
The kinetic reference ($\mathrm{kin}$) includes multipoles through
$L_{\max}=24$. We average the moments over $\nu_e,\bar\nu_e$ for the
electron-flavour group and over $\nu_\mu,\bar\nu_\mu,\nu_\tau,\bar\nu_\tau$
for the heavy-flavour group. For each group $\alpha$, we normalize the moments and their
scaled derivatives to the initial monopole,
\begin{equation}
  \mathcal A^{(\alpha)}_{\mathcal{M},\ell}(k,\eta)
  \equiv
  \left|
  \frac{\mathcal M^{(\alpha)}_{\mathrm{kin},\ell}(k,\eta)}
  {\mathcal M^{(\alpha)}_{\mathrm{kin},0}(k,\eta_i)}
  \right|,\qquad
  \mathcal A^{(\alpha)}_{\mathcal{D},\ell}(k,\eta)
  \equiv
  \left|
  \frac{\mathcal D^{(\alpha)}_{\mathrm{kin},\ell}(k,\eta)}
  {\mathcal M^{(\alpha)}_{\mathrm{kin},0}(k,\eta_i)}
  \right|.
  \label{eq:multipole_amplitude}
\end{equation}
For $\ell\ge2$, we use the projected rates $\Gamma_\ell^{(\alpha)}$ of
eq.~\eqref{eq:app_rayleigh_rates} to evaluate the timescale in
eq.~\eqref{eq:tau_eff}. The evolution equations retain the full
collision matrices. A component becomes excited when its normalized
amplitude first reaches $\varepsilon_{\mathrm{act}}=10^{-2}$. At each time, $\ell_{\mathrm{act}}$
is the highest order whose moment has reached the threshold.

For each component, the temperature of first excitation as a function of
$K_i$ defines its excitation front. In figure~\ref{fig:neutrino_activation}
we compare these fronts with two scale criteria. We use
$\mathrm{Kn}_k=k/(a\Gamma_2)$ for spatial transport and the energy-exchange
ratio $H/\Gamma_{\mathrm{mono}}$ for thermal coupling to the plasma. The
monopole rate differs from the quadrupole rate that governs shear relaxation,
for which $H/\Gamma_2=1$ is reached later, at $0.85\,\mathrm{MeV}$ for $\nu_e$
and $0.94\,\mathrm{MeV}$ for $\nu_{\mu,\tau}$ (compared with $1.21$ and
$1.46\,\mathrm{MeV}$ for $H/\Gamma_{\mathrm{mono}}=1$). Higher multipoles reach the threshold earlier at
larger $k$ because the streaming term coupling adjacent orders is
proportional to $k$.

In table~\ref{tab:prefix_closures}, $\mathcal M_2$, $\mathcal D_2$, and
$\mathcal M_3$ are the first omitted components of the perfect-fluid, NS,
and IS closures, respectively. At most wavenumbers, $\mathcal D_2$ reaches
the threshold after $\mathcal M_2$ and before $\mathcal M_3$. At longer
wavelengths, $\mathcal D_2$ reaches it before $\mathcal M_2$, pointing to a
long-wavelength reversal between NS and the perfect fluid; the two fronts
cross near $K_i=0.076$ for $\nu_e$ and $0.086$ for $\nu_{\mu,\tau}$.
At the electron-flavour crossing, the quadrupole grows with an
approximately constant complex phase, so that
$|\mathcal M_2'|=|\mathcal M_2|\,d\ln|\mathcal M_2|/d\eta$. By eqs.~\eqref{eq:tau_eff} and~\eqref{eq:scaled_derivative}, the equality
$|\mathcal D_2|=|\mathcal M_2|$ then implies
$d\ln|\mathcal M_2|/dN=\Gamma_2/H+\sqrt{1+\omega^2}$, where
$\omega=k/(aH)$; both sides equal approximately $3.46$. Because mode
excitation alone does not quantify the macroscopic error incurred by a given
closure, we next evaluate the closure errors directly.

\subsection{Projected errors and their dominant components}
\label{subsec:closure}

\begin{figure}[t]
  \centering
  \includegraphics[width=\textwidth]{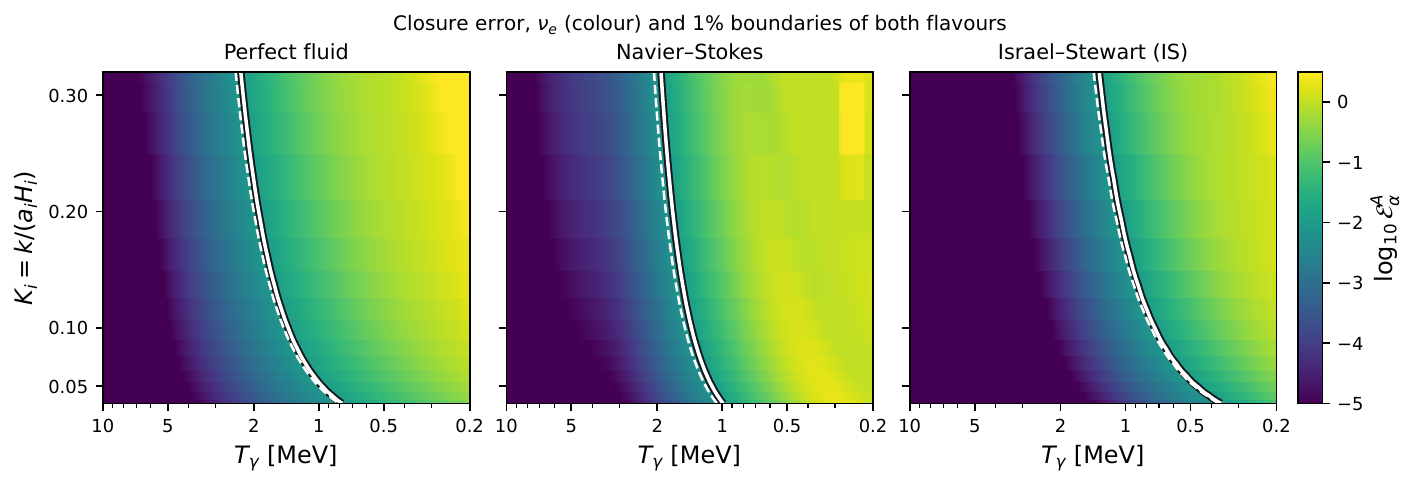}
  \caption{Projected errors from eq.~\eqref{eq:closure_moment_error} with
    $L_{\max}=24$ and $\Delta N=0.30$. The projections are $P_4$ for the
    perfect fluid, $P_5$ for NS and $P_6$ for IS. Colour shows
    $\log_{10}\mathcal E_{\nu_e}^A$. Solid and dashed white curves mark the
    $1\%$ boundaries for $\nu_e$ and $\nu_{\mu,\tau}$, respectively.}
  \label{fig:closure_errors}
\end{figure}

Legendre orthogonality fixes the angular weights $2\ell+1$ in the
convention of eq.~\eqref{eq:angular_expansion}. We give each moment and
its scaled derivative equal weight, without fitting a relative coefficient.
With the timescale of eq.~\eqref{eq:tau_eff}, the resulting norm is
\begin{equation}
  \|\boldsymbol{\mathcal{M}}\|^2
  =\sum_{\ell=0}^{L_{\max}}(2\ell+1)\!\left(|\mathcal{M}_\ell|^2+|\mathcal{D}_\ell|^2\right).
  \label{eq:closure_moment_innerproduct}
\end{equation}
Let $P_m$ retain entries $0$ through $m$ of the sequence,
\begin{equation}
  P_m\boldsymbol{\mathcal{M}}
  \equiv\big([\boldsymbol{\mathcal{M}}]_0,[\boldsymbol{\mathcal{M}}]_1,\ldots,[\boldsymbol{\mathcal{M}}]_m,0,0,\ldots\big).
  \label{eq:projection_operator}
\end{equation}
The projection $P_m$ acts on the sequence, whereas $P_\ell(\mu)$ in
eq.~\eqref{eq:angular_expansion} denotes a Legendre polynomial.
For closure $A$, we set $m(A)=m_{\mathrm{cut}}(A)+1$ so that $P_{m(A)}$
includes all retained components and the first omitted one.
The first omitted component is $\mathcal M_2$ for the perfect fluid,
$\mathcal D_2$ for NS, and $\mathcal M_3$ for IS. In the baseline comparison
we assign zero to this component in the fluid solution.
For NS, $\mathcal D_2^{\mathrm{NS}}=0$ represents the omission of the
time derivative from the quadrupole equation. We also test the derivative
of the reconstructed NS quadrupole in section~\ref{subsec:activation-boundaries}.

For $N>0$ we define the relative error over the preceding interval
$I_N=[\max(0,N-\Delta N),N]$ by
\begin{equation}
  \mathcal E_\alpha^A(k,N)
  \equiv
  \left[
  \frac{
  \displaystyle\int_{I_N}dN'\,
  \big\|P_{m(A)}\big(\boldsymbol{\mathcal{M}}^{(\alpha)}_{A}-\boldsymbol{\mathcal{M}}^{(\alpha)}_{\mathrm{kin}}\big)\big\|^2
  }{
  \displaystyle\int_{I_N}dN'\,
  \big\|P_{m(A)}\boldsymbol{\mathcal{M}}^{(\alpha)}_{\mathrm{kin}}\big\|^2
  }
  \right]^{1/2},
  \label{eq:closure_moment_error}
\end{equation}
with $\Delta N=0.30$. Here we evaluate this metric against the full kinetic
solution to validate the role of the first omitted component;
section~\ref{sec:conclusion} discusses how retained fluid variables can serve
as online estimators when no kinetic reference is evolved. We define the
$1\%$ error boundary as the first upward crossing of $\mathcal E_\alpha^A=0.01$;
since the plasma cools, a higher crossing temperature corresponds to an
earlier loss of accuracy (window and interpolation details are given in
appendix~\ref{app:numerical}).

Each retained component contributes the window integral of its weighted
squared difference from the kinetic solution to the numerator of
eq.~\eqref{eq:closure_moment_error}. For the first omitted component,
the difference reduces to the kinetic value up to a sign. To estimate
which terms dominate, we first consider a window short enough that the
integrands vary little across it.

\begin{itemize}
  \item For an odd truncation index $m_{\mathrm{cut}}=2\ell_*-1$, the first
    omitted moment is $\mathcal M_{\ell_*}$, with $\ell_*=2$ for the perfect
    fluid and $\ell_*=3$ for IS. Omitting this moment changes the streaming
    term at order $\ell_*-1$ and hence $\mathcal D_{\ell_*-1}$. If the
    resulting error in $\mathcal D_{\ell_*-1}$ and the errors in all other
    retained components are small compared with the omitted contribution,
    we obtain
  \begin{equation}
    \mathcal E_\alpha^A
    \simeq \frac{\sqrt{2\ell_*+1}\,\big|\mathcal{M}^{(\alpha)}_{\mathrm{kin},\ell_*}\big|}
    {\|P_{2\ell_*}\boldsymbol{\mathcal{M}}^{(\alpha)}_{\mathrm{kin}}\|}.
    \label{eq:closure_equivalence_odd}
  \end{equation}
  \item For an even truncation index $m_{\mathrm{cut}}=2\ell_*$, the first
    omitted component is $\mathcal D_{\ell_*}$. For NS ($\ell_*=2$), we keep
    the error in the quadrupole and assume that errors in the other retained
    components are subleading. We approximate the quadrupole collision
    term by a single relaxation rate and neglect both the dipole mismatch
    and octupole feedback. The kinetic balance then
    gives $\mathcal M_{A,\ell_*}\simeq\mathcal M_{\mathrm{kin},\ell_*}
    +\tau_{\ell_*}\mathcal M_{\mathrm{kin},\ell_*}'$. Thus
    $\Delta\mathcal M_{\ell_*}\equiv\mathcal M_{A,\ell_*}-\mathcal M_{\mathrm{kin},\ell_*}
    \simeq\beta_{\ell_*}\mathcal D_{\mathrm{kin},\ell_*}$, where
    $\beta_{\ell_*}=\tau_{\ell_*}/\tau_{\mathrm{eff},\ell_*}
    =1+\Omega_{\mathrm{macro}}/(a\Gamma_{\ell_*})$.
    Adding the two squared contributions gives
  \begin{equation}
    \mathcal E_\alpha^A
    \simeq \frac{\sqrt{(2\ell_*+1)(1+\beta_{\ell_*}^2)}\,\big|\mathcal{D}^{(\alpha)}_{\mathrm{kin},\ell_*}\big|}
    {\|P_{2\ell_*+1}\boldsymbol{\mathcal{M}}^{(\alpha)}_{\mathrm{kin}}\|}.
    \label{eq:closure_equivalence_even}
  \end{equation}
\end{itemize}

\begin{table}[t]
  \centering
  \small
  \setlength{\tabcolsep}{4.5pt}
  \renewcommand{\arraystretch}{1.15}
  \begin{tabular}{@{}lcccccccc@{}}
    \toprule
    Closure & $\mathcal{M}_0$ & $\mathcal{D}_0$ & $\mathcal{M}_1$ & $\mathcal{D}_1$ & $\mathcal{M}_2$ & $\mathcal{D}_2$ & $\mathcal{M}_3$ & Pair \\
    \midrule
    Perfect ($P_4$) & $<0.1$ & $<0.1$ & $0.3$ & $\mathbf{5.8}$ & $\mathbf{93.9}$ & -- & -- & $\mathbf{99.7}$ \\
    NS ($P_5$)      & $<0.1$ & $<0.1$ & $0.1$ & $4.8$ & $\mathbf{64.8}$ & $\mathbf{30.3}$ & -- & $\mathbf{95.1}$ \\
    IS ($P_6$)      & $<0.1$ & $<0.1$ & $<0.1$ & $0.1$ & $0.8$ & $\mathbf{5.4}$ & $\mathbf{93.7}$ & $\mathbf{99.1}$ \\
    \bottomrule
  \end{tabular}
  \caption{Percentage contributions to the projected squared error in
    eq.~\eqref{eq:closure_moment_error} at the first output with an error of
    at least $1\%$ ($K_i=0.1$, $\nu_e$, $\Delta N=0.30$). Bold type marks the
    first omitted component and its coupled neighbour. The final column
    gives the sum of their shares before rounding.}
  \label{tab:error_shares}
\end{table}

At $K_i=0.1$ for $\nu_e$, most of the projected squared error at the
first crossing comes from the first omitted component and its coupled
neighbour (table~\ref{tab:error_shares}). Together these two terms
account for $99.7\%$ of the squared error for the perfect fluid, $95.1\%$
for NS, and $99.1\%$ for IS. In each case $\mathcal M_0,\mathcal D_0$, and
$\mathcal M_1$ together contribute less than $0.4\%$.

For NS, the largest contribution comes from the retained quadrupole itself:
the discrepancy in $\mathcal M_2$ accounts for $64.8\%$ of the squared error
versus $30.3\%$ from the omitted $\mathcal D_2$ (a ratio of $2.14$, or a
window-norm ratio of $1.46$). The single-rate estimate accounts for most
of this ratio: the $|\mathcal D_2|^2$-weighted root-mean-square value of
$\beta_2$ over the window is $1.22$ ($1.27$ at the endpoint), about $17\%$
below the window-norm ratio, which reflects the momentum-dependent NS
response of eq.~\eqref{eq:app_ns_quad}.

As the plasma cools, weak scattering declines rapidly relative to cosmic
expansion and free streaming, allowing the omitted kinetic modes to grow so
that the projected errors generally increase
(figure~\ref{fig:closure_errors}); well after the first crossing, the NS
error becomes non-monotonic as the decaying quadrupole and streaming phases
shift. Across wavenumber, the $1\%$ boundaries reveal a clear regime
transition between the closures. At shorter wavelengths ($K_i=0.32$), the
perfect fluid loses $1\%$ accuracy for $\nu_e$ at $2.30\,\mathrm{MeV}$,
whereas NS holds until $1.92\,\mathrm{MeV}$. By $K_i=0.1$, the two
boundaries nearly coincide ($1.387$ vs.\ $1.389\,\mathrm{MeV}$ for the
perfect fluid and NS, compared with $0.733\,\mathrm{MeV}$ for IS), and at
longer wavelengths their order reverses. The two flavour groups follow the
same pattern, differing by at most $0.15\,\mathrm{MeV}$ for any given
closure, while evolving the quadrupole dynamically in the IS closure extends
$1\%$ accuracy by $0.60$--$0.73\,\mathrm{MeV}$ below NS across all
wavenumbers and both flavours. Together, the component decomposition in
table~\ref{tab:error_shares} and the boundary hierarchy in
figure~\ref{fig:closure_errors} confirm that the onset of $1\%$ error is
controlled by the first omitted mode and already reflects the
long-wavelength reversal seen in figure~\ref{fig:neutrino_activation}; we
next compare these error boundaries directly against the kinetic excitation
fronts and test the reversal on common observables.

\subsection{Error boundaries and excitation fronts}
\label{subsec:activation-boundaries}

\begin{figure}[t]
  \centering
  \makebox[\textwidth][c]{\includegraphics[width=1.10\textwidth]{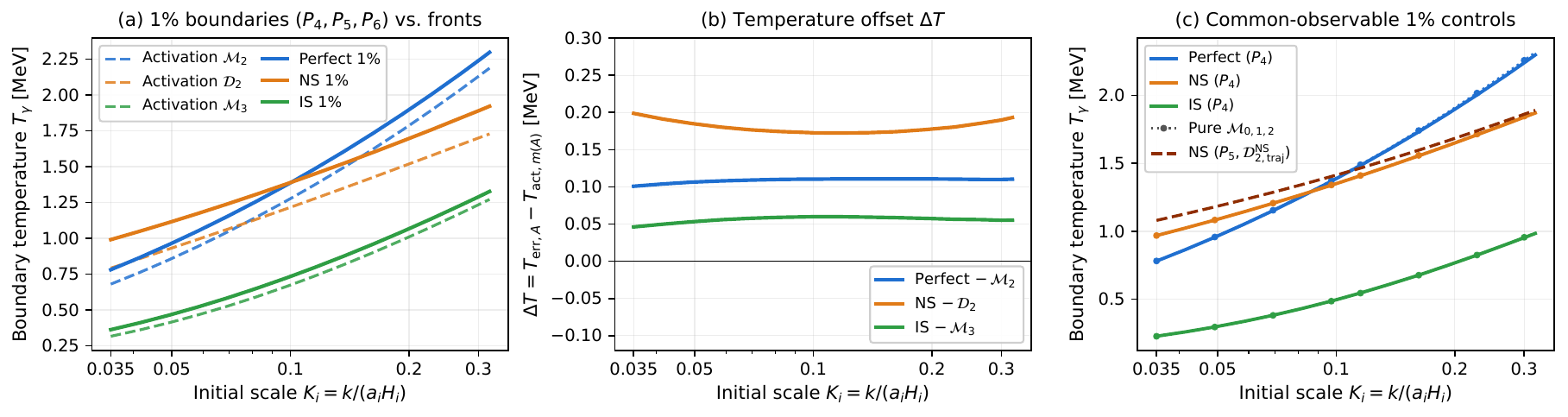}}
  \caption{First crossings for $\nu_e$. (a)~Solid curves show the $1\%$
    error boundaries for the perfect fluid ($P_4$), NS ($P_5$) and IS ($P_6$).
    Dashed curves show where the corresponding first omitted entries
    $\mathcal M_2,\mathcal D_2,\mathcal M_3$ reach $10^{-2}$ of the initial
    monopole amplitude. (b)~Temperature offsets defined in
    eq.~\eqref{eq:boundary_offset}. (c)~Boundaries obtained using a common
    $P_4$ projection (solid) or only $\mathcal M_0,\mathcal M_1,\mathcal M_2$
    (dotted with markers). The dashed brown curve shows the separate NS
    test on $P_5$ using the derivative of its reconstructed quadrupole.}
  \label{fig:activation_closure_boundaries}
\end{figure}

Equations~\eqref{eq:closure_equivalence_odd}
and~\eqref{eq:closure_equivalence_even} indicate that each closure's loss of
accuracy is governed by its first omitted component. Because excitation is
normalized to the initial monopole whereas the relative error compares two
solutions over a finite window against the evolving kinetic norm, the two
boundaries differ by a small offset. For flavour group $\alpha$
let $T^{(\alpha)}_{\mathrm{act},m(A)}$ denote the temperature at which
component $m(A)$ first reaches the excitation threshold and
$T^{(\alpha)}_{\mathrm{err},A}$ the temperature at which closure $A$
first reaches $1\%$ error. We define the offset
\begin{equation}
  \Delta T^{(\alpha)}_{A}(K_i)\equiv
  T^{(\alpha)}_{\mathrm{err},A}(K_i)-T^{(\alpha)}_{\mathrm{act},m(A)}(K_i).
  \label{eq:boundary_offset}
\end{equation}

Across $0.035\le K_i\le0.32$, the $1\%$ error boundaries closely follow the
corresponding excitation fronts
(figure~\ref{fig:activation_closure_boundaries}a,b). In the electron-flavour
group, the closure error crosses $1\%$ slightly before the omitted component
reaches $\varepsilon_{\mathrm{act}}=10^{-2}$, with temperature offsets of
$0.101$--$0.111\,\mathrm{MeV}$ for the perfect fluid,
$0.172$--$0.199\,\mathrm{MeV}$ for NS, and $0.046$--$0.060\,\mathrm{MeV}$
for IS. The larger NS offset reflects the additional error in its retained
quadrupole. The heavy-flavour group exhibits the same hierarchy with slightly
larger offsets ($0.110$--$0.123$, $0.191$--$0.227$, and
$0.050$--$0.067\,\mathrm{MeV}$, respectively). It also shows an analogous
long-wavelength reversal below $K_i\simeq0.114$, which shifts to
$K_i\simeq0.098$ under a common $P_4$ projection; at $K_i=0.035$, NS crosses
$1\%$ at $1.057\,\mathrm{MeV}$ versus $0.806\,\mathrm{MeV}$ for the perfect
fluid. Whereas the $1\%$ error boundary requires the full kinetic solution
as a reference, the excitation front depends only on the amplitude of the
first omitted component. Although we evaluate these fronts here from the
kinetic reference to obtain a closure-independent benchmark, their close
tracking indicates that estimating the leading omitted component locally
from retained fluid variables can serve as a proxy for the error boundary
without evolving the full Boltzmann hierarchy (section~\ref{sec:conclusion}).

The offsets depend on the excitation threshold, the window width, and
the growth rates of the components. For example, at $K_i=0.1$ we vary
$\varepsilon_{\mathrm{act}}$ through $0.003$, $0.01$, and $0.03$.
In that order, the electron-flavour offsets in MeV are
$(-0.339,0.110,0.459)$ for the perfect fluid, $(-0.120,0.173,0.434)$ for NS,
and $(-0.137,0.060,0.218)$ for IS. At the baseline threshold, the
$\mathcal D_2$ and $\mathcal M_2$ excitation fronts cross near $K_i=0.076$,
while the additional mismatch in the retained NS quadrupole shifts the
crossover between the NS and perfect-fluid $1\%$ error boundaries to
$K_i\simeq0.101$.

To compare all three closures on the same observables, we first use
$P_4$ and then omit all derivatives (figure~\ref{fig:activation_closure_boundaries}c).
At $K_i=0.035$ for $\nu_e$, the baseline error reaches $1\%$ at
$0.990\,\mathrm{MeV}$ for NS and $0.780\,\mathrm{MeV}$ for the perfect
fluid. Applying $P_4$ to both gives $0.968$ and $0.780\,\mathrm{MeV}$,
respectively. Using only $\mathcal M_0,\mathcal M_1,\mathcal M_2$, the
three moments that determine the scalar energy--momentum perturbations,
gives $0.969$ and $0.781\,\mathrm{MeV}$. NS thus loses accuracy earlier
in all three comparisons. Under a common $P_4$ projection, the $\nu_e$
crossover shifts slightly to $K_i\simeq0.087$, and at $K_i=0.1$ the crossing
temperatures are $1.387$, $1.351$, and $0.496\,\mathrm{MeV}$ for the perfect
fluid, NS, and IS, respectively. Relative to $P_6$, the $P_4$ projection
excludes the scaled quadrupole derivative and the octupole. At this
wavenumber the octupole accounts for most of the projected squared IS error
at the first $1\%$ crossing on $P_6$ (table~\ref{tab:error_shares}).

NS and the perfect fluid both neglect the octupole but treat the
quadrupole differently. In the single-rate model, the NS stress scales
as $\Gamma_2^{-1}$ at fixed dipole, $k$, and $a$. As the collision rate falls,
the kinetic stress lags behind the instantaneous NS value. If the window norm
of the NS quadrupole exceeds twice that of the kinetic quadrupole, the reverse
triangle inequality implies that setting the quadrupole to zero gives a
smaller quadrupole error. In the single-rate estimate of
eq.~\eqref{eq:closure_equivalence_even},
$\mathcal M_2^{\mathrm{NS}}\simeq\mathcal M_{\mathrm{kin},2}+\beta_2\mathcal D_{\mathrm{kin},2}$,
so when $\mathcal D_{\mathrm{kin},2}$ grows in phase with
$\mathcal M_{\mathrm{kin},2}$ this twofold overshoot sets in once
$|\mathcal D_{\mathrm{kin},2}|/|\mathcal M_{\mathrm{kin},2}|>1/\beta_2$.
Because $\beta_2=1+\Omega_{\mathrm{macro}}/(a\Gamma_2)>1$, the error
reversal occurs at a larger wavenumber than the
$|\mathcal D_2|=|\mathcal M_2|$ excitation crossing ($K_i\simeq0.101$ versus
$0.076$ for $\nu_e$).

For the three-moment comparison at $K_i=0.035$, the interpolated NS crossing
for $\nu_e$ occurs at $0.969\,\mathrm{MeV}$ (with the first sampled output
above $1\%$ at $0.964\,\mathrm{MeV}$), where the windowed NS quadrupole norm
is $3.06$ times the kinetic value; this overshoot further feeds into the
dipole through eq.~\eqref{eq:low_order_conservation}.

To test the effect of assigning zero to the scaled NS quadrupole
derivative on $P_5$, we replace that entry by the derivative of the
reconstructed quadrupole multiplied by the same timescale,
$\mathcal D_{2,\mathrm{traj}}^{\mathrm{NS}}=
\tau_{\mathrm{eff},2}(\mathcal M_2^{\mathrm{NS}})'$.
For $\nu_e$ the NS crossing temperature is then $1.413\,\mathrm{MeV}$ at $K_i=0.1$
and $1.080\,\mathrm{MeV}$ at $K_i=0.035$. The crossover with the perfect
fluid on $P_4$ shifts to $K_i\simeq0.109$. At the longest wavelength,
NS still reaches the threshold first.

\section{Conclusions and discussion}
\label{sec:conclusion}

We have established a quantitative applicability criterion for relativistic
fluid closures by organizing the Boltzmann multipole hierarchy into an
interleaved sequence of angular moments and timescale-weighted time
derivatives. This framework sits between full kinetic theory and
scale-ratio estimates: it provides quantitative, closure-specific diagnostics
that the conventional Knudsen number cannot, and, once suitable online
estimators are available, it could reduce the need to evolve the full
Boltzmann hierarchy.

Testing the criterion on linear perturbations of massless neutrinos during
39-channel weak decoupling on a flat FLRW background, we found that each
closure's $1\%$ projected error boundary closely tracks the excitation front
of its first omitted component: $\mathcal M_2$ for the perfect fluid,
$\mathcal D_2$ for NS, and $\mathcal M_3$ for the IS-type closure. At
$K_i=0.1$ for $\nu_e$, the first omitted component and its coupled neighbour
account for more than $95\%$ of the projected squared error at the $1\%$
crossing, with the discrepancy in the retained quadrupole alone contributing
nearly two thirds of the NS error.

A key physical consequence is that algebraic viscous closures do not
unconditionally improve upon ideal hydrodynamics. At long wavelengths, cosmic
expansion weakens collisions so rapidly that the shear response lags
appreciably over one relaxation time even when $k/(a\Gamma_2)<1$. This lag
is measured by $H/\Gamma_2$, not by the energy-exchange ratio
$H/\Gamma_{\mathrm{mono}}$, which reaches unity earlier. The
instantaneous NS stress then overshoots the kinetic quadrupole, causing NS to
reach $1\%$ error earlier than the perfect fluid even when evaluated solely on
the three energy--momentum moments $\mathcal M_{0,1,2}$. Evolving the
quadrupole dynamically in the IS-type closure eliminates this overshoot and
extends $1\%$ accuracy to lower temperatures across all wavenumbers tested.

Because the $1\%$ error boundaries track the first omitted components with
small offsets that vary little with wavenumber, these findings suggest
self-contained diagnostic estimators for hybrid Boltzmann--fluid
solvers~\cite{Lewis2000,Blas2011}. Rather than relying on a single Knudsen
threshold or evolving the full angular hierarchy throughout a simulation, a
solver can estimate the leading omitted component from the retained fluid
variables (for instance, by differentiating the algebraic NS stress to monitor
shear relaxation lag) and switch to a higher-order closure or kinetic
evolution only when required.

We neglected metric perturbations to isolate the effects of transport.
In conformal Newtonian gauge, the scalar potentials in the metric
$ds^2=a^2[-(1+2\Psi)d\eta^2+(1-2\Phi)d\boldsymbol{x}^2]$ would add a
source $\mathcal S_\ell^{(g)}$ to the hierarchy~\cite{MaBertschinger1995},
\begin{equation}
  \begin{aligned}
    \mathcal M_\ell'
    &=\frac{k}{2\ell+1}
    \left[\ell\mathcal M_{\ell-1}
    -(\ell+1)\mathcal M_{\ell+1}\right]
    +\mathcal C_\ell+\mathcal S_\ell^{(g)},\\
    \mathcal S_\ell^{(g)}
    &=4\overline{\mathcal M}_0
    \left(\Phi'\delta_{\ell0}
    +\frac{k\Psi}{3}\delta_{\ell1}\right)
    +\Psi\overline{\mathcal C}_0\delta_{\ell0}.
  \end{aligned}
  \label{eq:metric_source}
\end{equation}
Here $\overline{\mathcal M}_0$ is the background comoving energy moment,
$\overline{\mathcal C}_0$ is its collision source per unit conformal time,
and $\delta_{\ell 0},\delta_{\ell 1}$ are Kronecker deltas. When we define the collision
integral in the local frame, the lapse perturbation contributes the term
$\Psi\overline{\mathcal C}_0$ if the background exchanges energy.
The potentials drive the monopole and dipole directly. The quadrupole in
turn contributes to anisotropic stress and hence to the gravitational
slip $\Phi-\Psi$~\cite{BashinskySeljak2004}.

For $a_0=1$, the modes examined here span
$k\approx 4\times10^3$--$4\times10^4\,\mathrm{Mpc}^{-1}$, corresponding to
comoving wavelengths well below those entering the cosmic microwave background
damping tail~\cite{HuWhite1997}; assessing the impact on microwave background
observables therefore requires extending this framework to the coupled
Einstein--Boltzmann system on larger comoving scales.

For massive species, the particle speed $q/\sqrt{q^2+a^2m^2}$ depends on
momentum. The streaming term then couples angular and radial moments,
so the energy moments alone no longer form a closed streaming hierarchy.
An extension to nonlinear relativistic flows would also require local
measures of expansion and velocity gradients~\cite{Denicol2012,Berges2021}.

\clearpage
\begin{appendix}

\section{Weak-interaction collision kernels and fluid closures}
\label{app:collision_closures}

We set $a_i=1$ and use the same background evolution, weak reactions and
initial perturbations for the three closures and the kinetic reference in
section~\ref{sec:neutrino}. The closures differ in which angular moments
they evolve and how they determine the quadrupole.

\subsection{Collision operator}

We start from Fermi--Dirac spectra with zero chemical potentials. For the
homogeneous background we evolve one spectrum per flavour, assuming equal
neutrino and antineutrino occupations. We use the mean
$(\bar f_\mu+\bar f_\tau)/2$ for both heavy flavours when constructing the
linearized collision and mass matrices. For the perturbations we evolve
the six species separately. The locally equilibrated $e^\pm$--$\gamma$
plasma contributes a temperature perturbation at $\ell=0$ and a
longitudinal velocity perturbation at $\ell=1$.

For the 39 weak channels in table~\ref{tab:app_reactions}, we use tree-level
matrix elements in the Fermi limit~\cite{Grohs2016}. We average over initial
spins and include the incoming spin multiplicities in the integration
measure. Each collision contributes to all four legs of the reaction.
With labelled external momenta, the counting factors are $1/2$ for elastic
scattering of distinguishable particles, $1/8$ for elastic scattering of
identical particles and unity for pair annihilation and flavour conversion.
The factor $1/8$ accounts for permutations of identical particles in the
initial and final states and for reversal of the reaction.

\begin{table}[!hb]
  \centering
  \small
  \begin{tabular}{lr}
    \toprule
    Reaction class & Channels \\
    \midrule
    $s e^\pm\leftrightarrow s e^\pm$, $s=\nu_\alpha,\bar\nu_\alpha$ & 12 \\
    $e^-e^+\leftrightarrow\nu_\alpha\bar\nu_\alpha$ & 3 \\
    Distinct-flavour neutrino elastic scattering, including antiparticles & 12 \\
    Identical-particle $\nu\nu$ or $\bar\nu\bar\nu$ elastic scattering & 6 \\
    Same-flavour $\nu\bar\nu$ elastic scattering & 3 \\
    Flavour-changing $\nu_\alpha\bar\nu_\alpha\leftrightarrow\nu_\beta\bar\nu_\beta$ & 3 \\
    \midrule
    Total & 39 \\
    \bottomrule
  \end{tabular}
  \caption{Weak reactions in the collision operator. Each channel includes its inverse.}
  \label{tab:app_reactions}
\end{table}

For $1+2\leftrightarrow3+4$, let $F=f_1 f_2(1-f_3)(1-f_4)$ and
$B=f_3 f_4(1-f_1)(1-f_2)$ be the forward and reverse products including Pauli
blocking. We denote background values by overbars and write
$\psi_i=\delta f_i/[\bar f_i(1-\bar f_i)]$. The linear variation of $\mathcal F=F-B$ is
\begin{equation}
\begin{split}
  \delta\mathcal{F}={}&A_1\psi_1+A_2\psi_2-A_3\psi_3-A_4\psi_4,\\
  A_{1,2}={}&\bar F(1-\bar f_{1,2})+\bar B\bar f_{1,2},\qquad
  A_{3,4}=\bar F\bar f_{3,4}+\bar B(1-\bar f_{3,4}).
\end{split}
\label{eq:app_linearized_gain_loss}
\end{equation}
For a neutrino on leg $i$, the species block of the basis row
$\mathbf b_{\ell,i}$ contains the piecewise linear momentum basis functions
multiplied by $P_\ell(\mu_i)$. For $e^\pm$ the only entries are $E_i/T_\gamma$
at $\ell=0$ and $p_{z,i}/T_\gamma$ at $\ell=1$, with the $z$-axis along
$\boldsymbol k$. Define $\Delta\mathbf b_\ell=\mathbf b_{\ell,3}+\mathbf b_{\ell,4}
-\mathbf b_{\ell,1}-\mathbf b_{\ell,2}$. For reaction $r$, let $d\Pi_r$
denote the invariant phase-space measure and $\mathcal W_r$ the weight
including the squared amplitude and counting factor. The collision Jacobian
in weak form is
\begin{equation}
  \mathsf J_\ell=\sum_{r=1}^{39}\int d\Pi_r\,\mathcal W_r\,(\Delta\mathbf b_\ell)^T
  \left[\sum_{i=1}^{2}A_i\mathbf b_{\ell,i}-\sum_{i=3}^{4}A_i\mathbf b_{\ell,i}\right].
  \label{eq:app_J_weak}
\end{equation}
We integrate eq.~\eqref{eq:app_J_weak} by eight-dimensional scrambled Sobol
quasi-Monte Carlo (QMC) quadrature. With $N_q=14$ nodes in the comoving
momentum variable $y=q/(a_iT_{\gamma,i})\in[0,35]$, the blocks have dimension
$6N_q+1=85$ for $\ell=0,1$ and $6N_q=84$ for $\ell\ge2$.

Between time anchors we interpolate a rescaled collision matrix to preserve
energy and momentum conservation. Define $p_0=T_{\gamma,i}e^{-N}$ and
$\mathsf R_\ell=\mathrm{diag}(\mathsf I_{6N_q},T_\gamma/p_0)$ for $\ell=0,1$,
with $\mathsf R_\ell=\mathsf I_{6N_q}$ otherwise. We interpolate
$e^{8N}\mathsf R_\ell\mathsf J_\ell\mathsf R_\ell$ linearly in $N$ and undo
both rescalings at the evaluation time. In this basis the conservation
vectors are time independent, so they remain left null vectors between
anchors.

\subsection{Evolution equations and angular closures}

We evolve the weighted coefficients $\mathbf x_\ell=\mathsf M_\ell
\boldsymbol\psi_\ell$. For each neutrino species the mass matrix is the Gram
matrix of the momentum basis with weight
$T_{\gamma,i}^3 y^2\bar f(1-\bar f)/[2\pi^2(2\ell+1)]$.
We extend the last linear basis interval from $y=35$ to $55$ for radial
quadrature. We use 10 Gauss--Legendre points per interval for the mass
matrices in the evolution and 16 for the projected rates.
At $\ell=0,1$ we append a plasma block with entry
$e^{3N}\partial\rho_{\mathrm{pl}}/\partial T_\gamma$ or
$e^{3N}(\rho_{\mathrm{pl}}+P_{\mathrm{pl}})/T_\gamma$, respectively.
The subscripts $\nu$ and $\mathrm{pl}$ denote the neutrino and plasma blocks.
With $\omega=k/(aH)$, $c_s^2=dP_{\mathrm{pl}}/d\rho_{\mathrm{pl}}$ and
$\mathsf A_\ell=(e^{3N}/H)\mathsf J_\ell\mathsf M_\ell^{-1}$, the equations are
\begin{equation}
\begin{aligned}
  \frac{d\mathbf x_{\ell,\nu}}{dN}
  &=-i\omega\left[\frac{\ell}{2\ell+1}\mathbf x_{\ell-1,\nu}
  +\frac{\ell+1}{2\ell+1}\mathbf x_{\ell+1,\nu}\right]
  +\left[\mathsf A_\ell(N)\mathbf x_\ell\right]_\nu,\\
  \frac{dx_{0,\mathrm{pl}}}{dN}
  &=-i\omega\,x_{1,\mathrm{pl}}
  -\left(3c_s^2+\frac{d\ln T_\gamma}{dN}\right)x_{0,\mathrm{pl}}
  +\left[\mathsf A_0(N)\mathbf x_0\right]_{\mathrm{pl}},\\
  \frac{dx_{1,\mathrm{pl}}}{dN}
  &=-i\omega c_s^2\,x_{0,\mathrm{pl}}
  -\left(1+\frac{d\ln T_\gamma}{dN}\right)x_{1,\mathrm{pl}}
  +\left[\mathsf A_1(N)\mathbf x_1\right]_{\mathrm{pl}}.
\end{aligned}
\label{eq:app_discrete_hierarchy}
\end{equation}
In the numerical calculation we expand directly in $P_\ell(\mu)$.
The projected moments therefore carry an extra phase $(-i)^\ell$ relative
to eq.~\eqref{eq:angular_expansion}. This convention accounts for the
signs of the streaming terms and leaves the norms unchanged.

For the expanding system, we factor out a common infinitesimal temperature
perturbation. Initially $\psi_{\nu,0}=y$ for each neutrino and antineutrino
species, $\psi_{\mathrm{pl},0}=1$ and all higher multipoles vanish.
In the static bath of figure~\ref{fig:multipoles_thermal_benchmark}, we
perturb only the neutrinos and antineutrinos, with
$\psi_{\nu,0}\propto \tilde{p}=p/T_\gamma$ initially. For this calculation we
use the radial basis $(1,\tilde{p},\tilde{p}^2)$ for $\ell=0$ and
$(\tilde{p},\tilde{p}^2)$ for $\ell>0$,
with $L_{\max}=14$ and 65\,536 QMC points per channel.

For the NS closure in table~\ref{tab:app_closures}, we neglect
$d\mathbf x_{2,\nu}/dN$ and $\mathbf x_{3,\nu}$ in the $\ell=2$ balance
of eq.~\eqref{eq:app_discrete_hierarchy}. The least-squares solution is
\begin{equation}
  \mathbf x_{2,\nu}^{\mathrm{NS}}
  =\frac{2i\omega}{5}\,\mathsf A_{2,\nu}^{+}\mathbf x_{1,\nu}^{\mathrm{NS}},
  \label{eq:app_ns_quad}
\end{equation}
where $\mathsf A_{2,\nu}^{+}$ denotes the Moore--Penrose inverse with
a relative singular-value cutoff of $10^{-7}$. In the baseline calculation
this cutoff retains 75 of 84 directions up to and including the first
$1\%$ NS crossings. We evaluate the inverse at the midpoint of each step
to evolve the dipole and at each output time to reconstruct the quadrupole.

We advance the perturbations by second-order Strang splitting, holding
the coefficients fixed at their midpoint values. We take a half-step for
collisions and plasma expansion, a full streaming step and a second
half-step for collisions and plasma expansion. For each half-step we use
the matrix exponential. For streaming in the kinetic, perfect-fluid and IS
systems we apply the matrix exponential to the state vector with
\texttt{expm\_multiply}. For NS the algebraic quadrupole adds a stiff
viscous term to the streaming operator. We integrate the NS streaming step
with a two-stage, second-order, L-stable singly diagonally implicit
Runge--Kutta scheme.

\subsection{Projected rates and scaled derivatives}

We obtain the diagnostic rates by projecting the instantaneous collision
response onto specified perturbations. For $\ell\ge2$, the trial vector
$\mathbf v_\alpha$ has entries $p_0 y/T_\gamma$ for all species in
group $\alpha\in\{\nu_e,\nu_{\mu,\tau}\}$ and zero elsewhere. For the
monopole we perturb one flavour at a time, including its antiparticle.
In that block, $\mathbf w_\alpha$ and $\mathbf b_\alpha$ have entries
$p_0 y$ and $p_0 y/T_\gamma$, respectively, and vanish elsewhere.
The two projections give
\begin{equation}
\begin{aligned}
  \frac{\Gamma^{(\alpha)}_{\ell\ge2}(N)}{H(N)}
  &=-\frac{e^{3N}\,\mathbf v_\alpha^T\mathsf J_\ell(N)\mathbf v_\alpha}
  {H(N)\,\mathbf v_\alpha^T\mathsf M_\ell(N)\mathbf v_\alpha},\\
  \frac{\Gamma^{(\alpha)}_{\mathrm{mono}}(N)}{H(N)}
  &=-\frac{\mathbf w_\alpha^T\mathsf J_0(N)\mathbf b_\alpha}
  {H(N)\,C_\alpha(N)},
\end{aligned}
\label{eq:app_rayleigh_rates}
\end{equation}
where $C_\alpha=[g_\alpha p_0^5/(2\pi^2 T_\gamma)]\int_0^\infty
dy\,y^4\bar f_\alpha(1-\bar f_\alpha)$ is the energy response of the individual
nonthermal spectrum to this perturbation, with $g_\alpha=2$.
For the heavy flavours we report the geometric mean of the separate
$\Gamma_{\mathrm{mono}}/H=1$ crossing temperatures. We evaluate the ratios
in eq.~\eqref{eq:app_rayleigh_rates} at the anchors and interpolate their
logarithms with piecewise cubic Hermite polynomials (PCHIP) in $N$ for
$\ell\ge2$ and in $\ln T_\gamma$ for the monopole crossing.

We differentiate the PCHIP interpolants of
the real and imaginary parts of each moment with respect to $N$ and use
$d/d\eta=aH\,d/dN$. We set $\Gamma_0=\Gamma_1=0$ only in the derivative
weights of eq.~\eqref{eq:tau_eff} and retain energy and momentum exchange
in the evolution equations. In the baseline comparison the closure
assigns zero to components with $m>m_{\mathrm{cut}}$, including
$\mathcal D_2$ for NS on $P_5$. For the separate test in
figure~\ref{fig:activation_closure_boundaries}c, we differentiate the
reconstructed NS quadrupole to obtain
$\mathcal D_{2,\mathrm{traj}}^{\mathrm{NS}}$.

\begin{table}[t]
  \centering
  \small
  \setlength{\tabcolsep}{6pt}
  \begin{tabular}{@{}lccl@{}}
    \toprule
    Model & $m_{\mathrm{cut}}$ & Projection & Quadrupole treatment \\
    \midrule
    Perfect fluid & $3$ & $P_4$ & $\mathbf{x}_2=0,\ \mathcal{D}_2=0$ \\
    NS & $4$ & $P_5$ & Eq.~\eqref{eq:app_ns_quad},\ $\mathcal{D}_2=0$ \\
    IS & $5$ & $P_6$ & Evolve $\mathbf{x}_2$, retain $\mathcal{D}_2$ \\
    Kinetic reference & -- & Full & Dynamical ($L_{\max}=24$) \\
    \bottomrule
  \end{tabular}
  \caption{Angular evolution and baseline diagnostic entries for the expanding system.}
  \label{tab:app_closures}
\end{table}

\section{Numerical implementation and convergence tests}
\label{app:numerical}

We evolve the homogeneous background in 40 steps in $N$, with 2048 QMC
samples per channel per step. Between two half-steps of adiabatic expansion
we solve the collision equations implicitly at fixed total energy. For the
baseline perturbations we use 14 momentum nodes, $L_{\max}=24$ and 8192
samples per channel at each of eight Jacobian anchors. For the kinetic
reference and projected rates, we extend the background by one step and
add a ninth anchor beyond the interval used to compare the closures.
For figure~\ref{fig:neutrino_activation} we evolve the hierarchy on this
extended background in 260 steps down to $0.1\,\mathrm{MeV}$ and show
the results down to $0.2\,\mathrm{MeV}$.

For the closure comparisons we take 220 equal steps in $N$ from
$T_{\gamma,i}=10\,\mathrm{MeV}$ to $T_\gamma\simeq0.2\,\mathrm{MeV}$.
We locate the final $N$ by linear interpolation in the background
temperature table. Evaluating the PCHIP interpolant of $\ln T_\gamma$
at this $N$ gives a final temperature of $0.19971\,\mathrm{MeV}$.

We evaluate both integrals in eq.~\eqref{eq:closure_moment_error} by the
trapezoidal rule, starting at the first output inside the trailing window
and ending at the current output. Once the window is full, the sampled
interval spans $0.2931$ in $N$ for the nominal width $\Delta N=0.30$.
We interpolate linearly in temperature between the two outputs bracketing
the first crossing. To compute the component shares in
table~\ref{tab:error_shares}, we use the window ending at the later output.

\subsection{Angular truncation}

We test five angular cutoffs at 16 wavenumbers. We use 14 logarithmically
spaced values from $K_i=0.035$ to $0.32$ and add $0.1$ and $0.3$.
In table~\ref{tab:app_cutoff}, $\delta\mathcal M_{0:6}$ measures the
largest absolute deviation from the $L_{\max}=24$ reference among the
first seven entries of the sequence. These comprise the four moments
from $\mathcal M_0$ to $\mathcal M_3$ and the three derivatives
$\mathcal D_0,\mathcal D_1,\mathcal D_2$. We normalize the differences by
$|\mathcal M_{\mathrm{kin},0}(k,\eta_i)|$ and take the maximum over both
flavour groups, all wavenumbers and all outputs. The fraction of samples
for which the highest excited order differs from the reference is
$f_{\mathrm{act}}$.

At $L_{\max}=20$ the largest deviation is $8.57\times10^{-13}$ and
$f_{\mathrm{act}}=0$. The first $1\%$ crossing temperatures agree to
machine precision for all tested $L_{\max}\ge12$, because truncating at
$\ell=12$ affects the low-order moments only at lower temperatures, after the
first crossings have already occurred. In the $L_{\max}=24$
reference calculation on the same grid, the highest excited order is
18 and the largest normalized amplitude at $\ell=24$ is $9.42\times10^{-5}$.

\begin{table}[t]
  \centering
  \small
  \begin{tabular}{@{}lr@{\,}lc@{}}
    \toprule
    $L_{\max}$ & \multicolumn{2}{c}{$\delta\mathcal{M}_{0:6}$} & $f_{\mathrm{act}}\,[\%]$ \\
    \midrule
    8  & 9.48 & $\times10^{-2}$ & 5.27 \\
    12 & 5.83 & $\times10^{-4}$ & 1.68 \\
    16 & 7.42 & $\times10^{-8}$ & 0.23 \\
    20 & 8.57 & $\times10^{-13}$ & 0 \\
    24 & \multicolumn{3}{c}{Reference} \\
    \bottomrule
  \end{tabular}
  \caption{Angular-cutoff convergence relative to $L_{\max}=24$ across 16 wavenumbers, two
    flavour channels, and all sampled temperatures.}
  \label{tab:app_cutoff}
\end{table}

\subsection{Time and collision-kernel resolution}

We vary one resolution parameter at a time and record the largest absolute
shift in the temperature of the first $1\%$ crossing
(table~\ref{tab:app_boundary}). For the 20-node test we recompute the
nonlinear background and the linearized collision matrices. For the
16\,384-sample test we recompute the matrices on the baseline background
using the same Sobol scrambling. The largest shift in these paired tests,
about $4.9\,\mathrm{keV}$, occurs for NS when we increase the number of
samples. At $K_i=0.1$ for $\nu_e$, the 440-step run with the baseline
collision matrices gives $T_{\mathrm{err}}=1.387$, $1.388$ and
$0.733\,\mathrm{MeV}$ for the perfect fluid, NS and IS, respectively.

\begin{table}[!htb]
  \centering
  \small
  \setlength{\tabcolsep}{6pt}
  \begin{tabular}{@{}lccc@{}}
    \toprule
    Refinement & Perfect ($P_4$) & NS ($P_5$) & IS ($P_6$) \\
    \midrule
    Nodes $14\to20$ & 0.815 & 2.294 & 0.369 \\
    Samples $8192\to16384$ & 4.040 & 4.855 & 0.337 \\
    Anchors $5\to8$ & 0.162 & 0.111 & 0.367 \\
    Steps $220\to440$ & 3.723 & 2.669 & 0.597 \\
    \bottomrule
  \end{tabular}
  \caption{Maximum absolute shift of the $1\%$ boundary in keV over both flavour
    groups. The first two rows use $K_i=0.035,0.1,0.3$ with 440 steps. The
    last two use all 16 wavenumbers, with 220 steps for the anchor test and
    eight anchors for the time-step test.}
  \label{tab:app_boundary}
\end{table}

For the collision matrices recomputed in the resolution tests, the
largest normalized conservation residual
$\|\mathbf v^T\mathsf J_\ell\|_2/(\|\mathbf v\|_2\|\mathsf J_\ell\|_F)$
is approximately $4.83\times10^{-17}$. Here $\mathbf v$ is the discrete
energy conservation vector for $\ell=0$ and the longitudinal momentum
conservation vector for $\ell=1$.

NS reaches the error threshold before the perfect fluid at long wavelengths
for all three window widths $\Delta N=0.15,0.30,0.60$, although the
crossover wavenumber shifts. At $K_i=0.035,0.1,0.3$, the 440-step NS runs
give identical first-crossing temperatures for relative singular-value
cutoffs of $10^{-6},10^{-7},10^{-8}$ in both flavour groups. All three
cutoffs lie in the same singular-value gap at the baseline first crossings.

\end{appendix}

\begin{acknowledgments}
This work is supported by the National Key R\&D Program of China under Grant No.\ 2025YFE0217300.

\emph{AI usage disclosure:} During the preparation of this manuscript, the
authors used artificial intelligence (AI) tools for English language polishing
and for independent verification of analytical derivations and numerical code.
All scientific ideas, formulations, analyses, and interpretations are the
authors' own, and all authors take full responsibility for the content of this
manuscript.
\end{acknowledgments}

\section*{Code Availability Statement}
The accompanying reproducibility package contains the Python solvers,
plotting scripts and instructions for rebuilding the kinetic references.
The reproduction tests used Python 3.12.16, NumPy 2.3.5~\cite{Harris2020},
SciPy 1.17.0~\cite{Virtanen2020} and Matplotlib 3.10.8~\cite{Hunter2007}.

\section*{Data Availability Statement}
The accompanying reproducibility package includes the background histories,
collision matrices, moment trajectories and numerical tables used for the
figures and convergence tests. The file \texttt{boundary\_lookup\_table.csv}
lists the crossing temperatures for both flavour groups at all 16
wavenumbers used to compare the closures.

\clearpage
\bibliographystyle{jsty3-author}
\bibliography{main}

\end{document}